\documentclass[aps,prd,reprint,groupedaddress,nofootinbib,longbibliography]{revtex4-2}
\usepackage{amsmath,amssymb,bm}
\usepackage{graphicx}
\usepackage{microtype}
\usepackage[dvipsnames]{xcolor}
\usepackage[colorlinks=true,linkcolor=Maroon,urlcolor=Maroon,citecolor=Maroon]{hyperref}

\renewcommand{\arraystretch}{1.3}
\renewcommand{\Re}{\operatorname{Re}}
\renewcommand{\Im}{\operatorname{Im}}

\newcommand{\figorplaceholder}[1]{\IfFileExists{#1}{\includegraphics[width=0.45\textwidth]{#1}}{\fbox{\parbox[c][0.28\textwidth][c]{0.43\textwidth}{\centering\color{gray}\small Figure file \texttt{#1}\\ not included in the source}}}}

\begin{document}

\title{Four Fermi Apart? Compact and Molecular $X$ in the Effective Range}

\author{E.~Nebbia and A.D.~Polosa}
\affiliation{Dipartimento di Fisica, Sapienza Universit\`a di Roma, Piazzale Aldo Moro 2, I-00185 Rome, Italy}
\affiliation{INFN Sezione di Roma, Piazzale Aldo Moro 2, I-00185 Rome, Italy}

\date{\today}

\begin{abstract}
The sign of the effective range $r_0$ is the classic discriminator between
compact and molecular particles. For the deuteron a lineshape built from a ghost field with
coupling near the Landau value gives $r_0>0$~\cite{Carducci:2026fbz}; the same
coupling would give a molecular $X(3872)$ a large positive $\Re(r_0)$. This
extrapolation is incorrect: the pole residue is still close to the Landau coupling, but
the ghost coupling grows, giving a positive term $O(1/m_\rho)$ summed to the dominant $-1/\sqrt{2m\delta}$ term of the charged threshold. The molecular and compact pictures of the $X$ thus
differ in the value of $r_0$, not its sign. A coupled-channel delta-shell model
with unstable $D^*$ mesons and pion and photon exchange in the distorted-wave
Born approximation gives $-1.2\lesssim\Re(r_0)\lesssim-1.1$~fm and
$0.14\lesssim\Im(r_0)\lesssim0.28$~fm, four fermi above the Flatt\'e (compact)
$-5.34$~fm~\cite{LHCb:2020xds,Esposito:2021vhu}. A molecular-lineshape fit of
the $X$ data would discriminate.
\end{abstract}

\maketitle
 
\section{Introduction}
\label{sec:intro}

Is the $X(3872)$~\cite{Belle:2003nnu}, which lies a few tens of keV below the $D^0\bar D^{*0}$ threshold~\cite{ParticleDataGroup:2024cfk}, a compact tetraquark~\cite{Maiani:2004vq} or a deuteron-like $D\bar D^*$ molecule~\cite{Tornqvist:2004qy,Braaten:2003he}?
From Refs.~\cite{Weinberg:1962hj,Weinberg:1965zz} we learned that the effective range $r_0$ is a discriminator: it is positive for a molecule~\cite{Smorodinsky:1948,Germani:2026jog} ($r_0^{\rm exp}=+1.75$ fm~\cite{deSwart:1995ui} for the deuteron) and large and negative for an elementary state.
The LHCb Flatt\'e $(f_-)$ fit~\cite{LHCb:2020xds} gives $r_0=-5.34$ fm~\cite{Esposito:2021vhu}, seeming to favor the compact picture.
However, the Flatt\'e $(f_-)$ lineshape is derived from a Lagrangian in which $X$, $D$ and $\bar D^*$ are all elementary fields~\cite{Esposito:2025hlp,Carducci:2026fbz}: the value $-5.34$ fm is only a consistency check of the compact model.

A molecular $X$ can be described instead by introducing an auxiliary ghost field coupled to the continuum, as shown in Refs.~\cite{Kaplan:1996nv,Carducci:2026fbz}. This leads to the lineshape $f_+$ of Eq.~\eqref{eq:KF}, where $y$ is the coupling of the auxiliary field to the $D\bar D^*$ pair and $\Delta$ its bare energy. Neglecting the widths, the effective range expansion of $f_\pm$ gives~\cite{Carducci:2026fbz}
\begin{equation}
  r_0^{\pm}=\pm\frac{2\pi}{m^2g_\pm^2}-\frac{1}{\sqrt{2m\delta}}\, ,
  \label{eq:r0pm}
\end{equation}
where $m$ is the reduced mass of the $D^0\bar D^{*0}$ pair, $g_+\equiv y$, $g_-$ is the coupling of the elementary $X$ in the Flatt\'e amplitude, and the last term is the contribution of the charged $D^+D^{*-}$ threshold, which lies $\delta\simeq8.2$~MeV above the neutral one~\cite{Baru:2021ldu}. The compact $r_0^-$ is negative by construction, while the molecular one is bounded from below, $\Re(r_0^+)\geq-1/\sqrt{2m\delta}\simeq-1.57$~fm.

How large is the first term of $r_0^+$? The natural reference for $y$ is the Landau coupling of a shallow bound state to its constituents~\cite{Landau:1960ohu,Weinberg:1965zz,Esposito:2025hlp},
\begin{equation}
  g_B^2=\frac{2\pi}{m}\sqrt{\frac{2B}{m}}\, ,
  \label{eq:landau}
\end{equation}
with $B$ the binding energy. As shown in Ref.~\cite{Carducci:2026fbz}, for the deuteron there is a fine-tuning between its binding energy $B=2.22\ \text{MeV}$ and the range of the interaction between its constituents, $R=1/\Lambda\simeq 1/m_\pi$, such that 
\begin{equation}
  y\simeq \sqrt{2}g_B\, ,\qquad f_+(E)\simeq-\frac{m}{2\pi}\,\frac{2g_B^2}{E+B}\, ,
  \label{eq:xi}
\end{equation}
where the factors $\sqrt{2}$ and $2$ come from Clebsch--Gordan coefficients.
Carrying these properties over to the $X(3872)$ (without the Clebsch--Gordan coefficients), in a coupled-channel framework and neglecting decay widths, we get the estimate
\begin{equation}
    r_0^+=\frac{1}{\sqrt{2mB}}-\frac{1}{\sqrt{2m\delta}}\, ,
    \label{r0naive}
\end{equation}
which, since $B=0.05\ \text{MeV}$ is very small, would give a large and positive $\Re(r_0)$: the sign of $r_0$ would then sharply separate the two interpretations.

However, as we show in the rest of the paper, this estimate does not hold for the $X(3872)$: the binding momentum and the inverse range of the binding interaction, comparable for the deuteron, are here widely separated. The binding momentum is small, $\sqrt{2mB}\approx10$~MeV, while the range of the binding interaction is not set by the pion: since $D^*\to D\pi$ is open, pion exchange can happen on shell and produces a complex, oscillatory non-binding potential~\cite{Esposito:2023mxw,Carducci:2026fbz}, and the scale $\Lambda$ near the mass of the $\rho$ meson, the first integrated out degree of freedom of our model. With these numbers, and using the formulas of Ref.~\cite{Carducci:2026fbz} in the single-channel case, we find $r_0^{(1)}\simeq 4/(3\Lambda)$; for the full two-channel case we therefore expect 
\begin{equation}
  r_0\simeq-\frac{1}{\sqrt{2m\delta}}+O\left(\frac{1}{\Lambda}\right)\, ,
  \label{eq:r0estimate}
\end{equation}
which, for $\Lambda\gg m_\pi$, gives $\Re(r_0)<0$.
The relevant question is then not the sign of $r_0$ but its value, once all the relevant contributions are included:
\begin{itemize}
  \item The charged threshold and the instability of the $D^{*0}$ and $D^{*+}$ mesons, which make $r_0$ complex and must be treated non-perturbatively.
  \item Pion exchange, which can happen on shell since $D^*\to D\pi$ is open~\cite{Fleming:2007rp,Baru:2011rs}. In the molecular scenario with a single threshold, a leading-order contact interaction (a $\delta^3(\bm r)$ potential) gives $r_0=0$~\cite{Kaplan:1996nv,Phillips:1996ae} and pion exchange adds small complex corrections: $r_0=(-0.18+0.13\,i)$ fm at $B=0.05$ MeV~\cite{Esposito:2023mxw}.
  \item The finite range of the interaction. For the deuteron, the bare $\delta^3(\bm r)$ does not reproduce the measured $r_0$, while a delta-shell of radius $R=1/\Lambda$ does, with $\Lambda\simeq m_\pi$ set by the mass of the first integrated out degree of freedom~\cite{Carducci:2026fbz}. If the $X$ is a molecule, the same must hold for it, with $\Lambda\sim m_\rho$, since the pion potential is explicitly taken into account in the theory.
\end{itemize}
In this paper we solve the coupled-channel delta-shell model, treating the width of the $D^*$ exactly and pion and photon exchange in the distorted-wave Born approximation (DWBA). We find a window for $r_0$ (Table~\ref{tab:summary}) in agreement with Eq.~\eqref{eq:r0estimate}: $r_0$ is slightly larger than the charged-threshold term, and about four fermi above the Flatt\'e value. This window constrains the parameters that a molecular $f_+$ fit must extract: a good fit with $r_0$ inside the window would support a molecular $X$; otherwise the compact one is favored. In the rest of the paper we derive our estimate of $r_0$: Sec.~\ref{sec:molecular} builds the model and Sec.~\ref{sec:results} presents and discusses the results; Sec.~\ref{sec:conclusions} states our conclusions and in Appendix~\ref{app:couplings} we determine the couplings.

\begin{table}[t]
\centering
\caption{Effective range $r_0$ (fm) in the different models.}
\label{tab:summary}
\footnotesize
\renewcommand{\arraystretch}{1.25}
\begin{tabular}{p{4.4cm} p{3.6cm}}
\hline\hline
Model & $r_0$ [fm] \\
\hline
$X$, Flatt\'e $(f_-)$ (LHCb)~\cite{LHCb:2020xds,Esposito:2021vhu} & $-5.34$ \\
$X$, $\delta^3(\bm r)$ + pion DWBA~\cite{Esposito:2023mxw} & $-0.18+0.13\,i$ \\
$X$, $f_+$~\cite{Carducci:2026fbz} & $\Re(r_0)\geq-1.57$ \\
$X$, $f_+$ with $y\simeq g_B$, Eq.~\eqref{r0naive} & $\approx+18$ \ ($B=50$~keV) \\
Deuteron, $f_+$~\cite{Carducci:2026fbz} & $+1.75$ \ (exp.\ $+1.75$~\cite{deSwart:1995ui}) \\
$X$, delta-shell + DWBA (this work) & $-1.2\lesssim\Re(r_0)\lesssim-1.1$, \newline $0.14\lesssim\Im(r_0)\lesssim0.28$ \\
\hline\hline
\end{tabular}
\end{table}

\section{The model for a molecular $X(3872)$}
\label{sec:molecular}
 
\subsection{Molecular lineshape and effective range}
 
In the molecular scenario the $X(3872)$ is a bound state of a $D$ and a $\bar D^*$ meson.
Its lineshape can be obtained by replacing the contact interactions with an auxiliary ghost field~\cite{Kaplan:1996nv,Carducci:2026fbz} coupled to the $D\bar D^*$ continuum, leading to
\begin{equation}
  f_{+}(E)=\frac{m}{2\pi}\,
   \frac{y^2}{E-\Delta-\dfrac{i}{2}\!\left[\dfrac{m\,y^2}{\pi}\,\rho(E)+\Gamma(E)\right]} ,
  \label{eq:KF}
\end{equation}
with
\begin{equation}
  \rho(E)=\sqrt{2m\left(E+\frac{i}{2}\Gamma_0\right)}+\sqrt{2m\left(E-\delta+\frac{i}{2}\Gamma_+\right)}\, ,
\end{equation}
where $E$ is measured from the $D^0\bar D^{*0}$ threshold, $\Gamma_+=83.4\ \text{keV}$ is the decay width of the $D^{*+}$~\cite{ParticleDataGroup:2024cfk} and $\Gamma_0=55.4\ \text{keV}$ is the width of the $D^{*0}$~\cite{Braaten:2020iye}. The splitting between the $D^+D^{*-}$ and $D^0\bar D^{*0}$ thresholds is $\delta\simeq 8.2\ \text{MeV}$, and $m\approx967\ \text{MeV}$ is the reduced mass of the $D^0\bar D^{*0}$ system~\cite{ParticleDataGroup:2024cfk}.
Here $y$ is the coupling of the auxiliary field to the $D\bar D^*$ pair, $\Delta$ is its bare energy and $\Gamma(E)$ accounts for the inelastic decay channels of the $X$.
This parametrization accounts for the second threshold, the $D^*$ instabilities and the inelastic decay channels of the $X$.
 
For comparison, the compact scenario corresponds to the same auxiliary-field construction with the normal-sign kinetic term, which gives the non-relativistic Flatt\'e amplitude $f_-(E)$~\cite{Carducci:2026fbz}
\begin{equation}
  \begin{aligned}
  f_-(E)={}&-\frac{m\,g_-^2}{2\pi}\,\bigg\{E-\Delta+\frac{i}{2}\Gamma_r\\
  &+i\frac{m\,g_-^2}{2\pi}\Big[\sqrt{2mE}+i\sqrt{-2m\left(E-\delta\right)}\Big]\bigg\}^{-1}\, ,
  \end{aligned}
  \label{eq:flatte}
\end{equation}
where $g_-$ is the purely phenomenological coupling of an elementary $X$ to the $D\bar D^*$ pair, $\Delta$ is the Flatt\'e mass parameter and $\Gamma_r$ a residual inelastic width. Denoting by $\sigma$ the sign of the kinetic term of the auxiliary field~\cite{Carducci:2026fbz}, Eq.~\eqref{eq:flatte} is obtained for $\sigma=+1$ and Eq.~\eqref{eq:KF} for $\sigma=-1$: in both cases $\Delta$ is the bare energy of the auxiliary field, and the two parametrizations differ only by this sign.
 
We define the scattering length $a_0$ and the effective range $r_0$ from the scattering amplitude $f$ as
\begin{equation}
  f^{-1}(k)=-\frac{1}{a_0}+\frac{r_0}{2}\,k^2-ik+O(k^4)\, . 
  \label{eq:ERE}
\end{equation}
To perform the effective range expansion of Eq.~\eqref{eq:KF}, we impose the on-shell condition for the unstable initial and final states, $E+\frac{i}{2}\Gamma_0\equiv\frac{k^2}{2m}$, with $k$ the real scattering momentum.
Defining $\Gamma\left(E=\frac{k^2}{2m}-\frac{i}{2}\Gamma_0\right)\equiv\Gamma_a+\Gamma_b k^2$ and expanding $f_+^{-1}\left(E=\frac{k^2}{2m}-\frac{i}{2}\Gamma_0\right)$ to $O(k^2)$, we obtain
\begin{equation}
  r_0 = -\frac{1}{\sqrt{2m\delta - im(\Gamma_+ - \Gamma_0)}} + \frac{2\pi}{m^2y^2}-i\frac{2\pi}{my^2}\Gamma_b\, .
  \label{r0KF}
\end{equation}
The imaginary part of $r_0$ receives contributions from both the $D^*$ instabilities and the inelastic channels.
Since $y^2>0$ and $\Gamma_+-\Gamma_0\ll\delta$, we get the lower bound $\Re(r_0)\gtrsim-1/\sqrt{2m\delta}\simeq-1.57$ fm quoted in Table~\ref{tab:summary}, as discussed in Ref.~\cite{Carducci:2026fbz}.
 
\subsection{Coupled-channel problem}
 
As shown in Ref.~\cite{Carducci:2026fbz}, the deuteron can be described as a molecule both in a low-energy effective field theory and with a delta-shell potential~\cite{Kaplan:1996nv}.
The same should hold for the $X$ under the molecular hypothesis.
The proximity of the charged threshold forces us to solve a coupled-channel problem, built from the neutral $D^0\bar D^{*0}$ and the charged $D^\pm D^{*\mp}$ pairs.
We adopt the isospin and charge-conjugation conventions of Ref.~\cite{Esposito:2025hlp}: the two $C=+1$ channels are interpolated by $(\bar D^0D^{*0})_+=\bar D^0D^{*0}+D^0\bar D^{*0}$ and $(D^-D^{*+})_+=D^-D^{*+}+D^+D^{*-}$ and the isosinglet combination is $(\bar D^0D^{*0})_+-(D^-D^{*+})_+$.
The procedure is the following:
(I) we start from the interaction Lagrangian for $D$ mesons, as in Ref.~\cite{Esposito:2025hlp};
(II) we take the non-relativistic limit and extract the interaction potential;
(III) we regularize the potential by spreading it over the typical interaction distance:
\begin{equation}
\begin{aligned}
    \mathcal{L}_{\rm int}& =
    \frac{\lambda_0}{2}(\bar D \bm{D})^\dagger \cdot \mathcal{P}_S \cdot (\bar D \bm{D})\ \underset{\text{NR}}{\Longrightarrow}\ V(r)=\lambda_0\,\delta^3\!\left(\bm r\right) \mathcal{P}_S \\
    &\underset{\text{REG}}{\Longrightarrow}\ V(r)=\frac{\lambda_0}{4\pi R^2}\,\delta\!\left(r-R\right) \mathcal{P}_S,
\end{aligned}
\label{eq:Lint}
\end{equation}
where $R=1/\Lambda$ is the range of the potential, $\mathcal{P}_S = \left(\begin{smallmatrix} 1 & -1 \\ -1 & 1 \end{smallmatrix}\right)$ is twice the isosinglet projector in the two-channel space and the factor $1/2$ is absorbed into the normalization of the charge-conjugation $C=+1$ scattering states.
 
\subsection{Pion and photon exchange}
 
We explicitly take into account the interactions between $D$ mesons mediated by the lightest degrees of freedom of the strong and electromagnetic interactions: pions and photons.
These particles can be produced on-shell in the scattering, so they cannot be integrated out of the theory, and their effect is not already accounted for by the effective field theory of the $D$ mesons alone~\cite{Fleming:2007rp,Baru:2011rs,Esposito:2023mxw}.
From Ref.~\cite{Esposito:2023mxw} we read off the S-wave projection of the potential $V_w$ generated by pion exchange between neutral channels
\begin{align}
    (V_w)_{ij} &= -3\beta\int \frac{d^3q}{(2\pi)^3}\,\frac{q_i q_j\, e^{i\bm{q}\cdot\bm{r}}}{\bm{q}^2-\mu^2-i\epsilon} \notag\\
    &= -\beta\left(\delta^3(\bm{r}) + \mu^2\,\frac{e^{i\mu r}}{4\pi r}\right)\delta_{ij}\, ,
    \label{eq:Vw}
\end{align}
where $i,j$ are the polarization indices of the $D^*$ in the initial and final states.
The interactions between neutral and charged $D$ mesons, pions and photons are given in Ref.~\cite{Casalbuoni:1996pg}, where the convention used is that the isosinglet state is $(\bar D^0D^{*0})_++(D^-D^{*+})_+$.
The convention of Ref.~\cite{Esposito:2025hlp} is recovered by the field redefinition $D^{-}\to-D^{-}$, $D^{*-}\to-D^{*-}$.
In this convention the pion and photon exchange potential in the two-channel formalism reads
\begin{align}
    V_{\text{exch}}=&-\begin{pmatrix}\alpha&-2\alpha\\-2\alpha&\alpha\end{pmatrix}\frac{e^{i\mu r}}{r}-\begin{pmatrix}\tilde{\alpha}_1&0\\0&\tilde{\alpha}_2\end{pmatrix}\frac{e^{i\tilde\mu r}}{r} \notag\\
    &-\begin{pmatrix}\beta+\tilde{\beta}_1&-2\beta\\-2\beta&\beta+\tilde{\beta}_2\end{pmatrix}\delta^3(\bm r)\, ,
    \label{eq:Vexch}
\end{align}
where we have defined, for the pion potential,
\begin{equation}
    \mu^2 = 2m_\pi(m_{D^*}-m_D-m_\pi)  \simeq (43~\text{MeV})^2 \, ,
\end{equation}
and for the photon potential
\begin{equation}
    \tilde\mu^2 = (m_{D^*}-m_D)^2\simeq (142~\text{MeV})^2 \, .
\end{equation}
Using the results of Appendix~\ref{app:couplings}, for the pion potential we have
\begin{equation}
    \beta=\frac{g_\pi^2}{6 f_\pi^2}=3.3\times10^{-6}\ \text{MeV}^{-2}\, , \quad \alpha=\frac{\mu^2}{4\pi}\beta=5.0\times10^{-4}\, ,
\end{equation}
while for the photon potential we have
\begin{align}
    \tilde{\beta}_1&=\frac{e^2\mu_0^2}{6}=4.5\times10^{-8}\ \text{MeV}^{-2}\, , \notag\\
    \tilde{\alpha}_1&=\frac{\tilde{\mu}^2}{4\pi}\tilde{\beta}_1=7.2\times10^{-5} \, ,\\
    \tilde{\beta}_2&=\frac{e^2\mu_\pm^2}{6}=3.5\times10^{-9}\ \text{MeV}^{-2}\, , \notag\\
    \tilde{\alpha}_2&=\frac{\tilde{\mu}^2}{4\pi}\tilde{\beta}_2=5.6\times10^{-6} \, .
\end{align}
Since $\tilde \beta_2\ll\tilde\beta_1\ll\beta$, we neglect the short-range part of photon exchange and, with it, the small short-range isospin violation it induces.
As argued in Ref.~\cite{Esposito:2023mxw}, we include the short-distance part of pion exchange in our delta-shell model, obtaining
\begin{equation}
\begin{aligned}
    V_{\delta}(r) &= \frac{\delta(r-R)}{4\pi R^2}\,\widetilde{V}, \\[2pt]
    \widetilde{V} &= \begin{pmatrix} \lambda_0-\beta & -(\lambda_0-2\beta) \\ -(\lambda_0-2\beta) & \lambda_0-\beta \end{pmatrix}.
\end{aligned}
\label{eq:Vshell}
\end{equation}
Under the working assumption that the $X$ is generated through the isosinglet channel, consistent with the fact that no isotriplet partner of the $X$ has been observed so far, we can project $V_\delta$ onto $\mathcal{P}_S$.
After the redefinition $\lambda_0-3\beta/2\to\lambda_0$, we obtain
\begin{equation}
     V_{\delta}(r) = \lambda_0\,\mathcal{P}_S\,\frac{\delta(r-R)}{4\pi R^2}\, .
     \label{eq:Vdelta}
\end{equation}
 
\subsection{Exact solution of the delta-shell scattering problem}
 
The scattering problem is solved exactly with the Lippmann--Schwinger equation
\begin{equation}
    |\psi^{\pm}\rangle = |\phi_E^\pm\rangle + G_0^{\pm} V_\delta |\psi^{\pm}\rangle\, .
    \label{LS}
\end{equation}
We define the spherical Bessel and Hankel functions
\begin{equation}
  j_0(x)=\frac{\sin x}{x}\, , \qquad
  h_0^{(\pm)}(x)=\pm\frac{e^{\pm ix}}{ix}\, ,
\end{equation}
and we write $h_0(x)\equiv h_0^{(+)}(x)$, so that $h_0(-x)=h_0^{(-)}(x)$.
We also define the analytically continued channel momenta $\kappa_0^\pm=\sqrt{2m\left(E^\pm\pm\frac{i}{2}\Gamma_0\right)}$ and $\kappa_+^\pm=\sqrt{2m\left(E^\pm\pm\frac{i}{2}\Gamma_+-\delta\right)}$, with $E^+=E$ and $E^-=E^*$, where the branch of the square roots is fixed by $\Im\kappa^+>0$ (physical sheet), such that $\kappa^-=(\kappa^+)^*$. The free propagators of the unstable pairs are
\begin{equation}
    G_0^{\pm}(E)=
    \begin{pmatrix}
        \dfrac{1}{E^\pm-\dfrac{p^2}{2m}\pm i\dfrac{\Gamma_0}{2}} & 0 \\[3mm]
        0 & \dfrac{1}{E^\pm-\dfrac{p^2}{2m}-\delta\pm i\dfrac{\Gamma_+}{2}}
    \end{pmatrix}\, .
\end{equation}
For S-wave scattering we choose the asymptotic unstable state $\phi_E^\pm=j_0(\kappa_0^\pm r)$ in the neutral channel.
By calling $\mathcal{G}_{1,2}^{\pm}$ the S-wave components of the free retarded ($+$) and advanced ($-$) propagators of the two channels evaluated at $r=r'=R$ we have
\begin{align}
    \mathcal{G}_1^{\pm} &= \mp\frac{m}{2\pi}\, i\kappa_0^{\pm}\, j_0(\kappa_0^{\pm}R)\,h_0(\pm\kappa_0^{\pm}R)\, ,\\
    \mathcal{G}_2^{\pm} &= \mp\frac{m}{2\pi}\, i\kappa_+^{\pm}\, j_0(\kappa_+^{\pm}R)\,h_0(\pm\kappa_+^{\pm}R)\, , 
\end{align}
and the determinant of the coupled $2\times2$ system
\begin{equation}
  D^{(\pm)}=1-\lambda_0\big(\mathcal{G}_1^{\pm}+\mathcal{G}_2^{\pm}\big)\, .
\end{equation}
We can then solve Eq.~\eqref{LS}, obtaining
\begin{equation}
  \psi_1^{\pm}(r) =
  \begin{cases}
    j_0(\kappa^\pm_0r) + \,\dfrac{\lambda_0\mathcal{G}_1^{\pm}\,j_0(\kappa^\pm_0r)}{D^{(\pm)}}\, , & r<R \\[4mm]
    j_0(\kappa^\pm_0r) + \dfrac{h_0(\pm \kappa_0^{\pm} r)}{h_0(\pm \kappa_0^{\pm} R)}\,\dfrac{\lambda_0\mathcal{G}_1^{\pm}\,j_0(\kappa^\pm_0R)}{D^{(\pm)}}\, , & r>R
  \end{cases}
  \label{psi1X}
\end{equation}
\begin{equation}
  \psi_2^{\pm}(r) =
  \begin{cases}
    -\dfrac{j_0(\kappa_+^{\pm} r)}{j_0(\kappa_+^{\pm} R)}\,\dfrac{\lambda_0\mathcal{G}_2^{\pm}j_0(\kappa^\pm_0R)}{D^{(\pm)}}, & r<R \\[4mm]
    -\dfrac{h_0(\pm\kappa_+^{\pm} r)}{h_0(\pm\kappa_+^{\pm} R)}\,\dfrac{\lambda_0\mathcal{G}_2^{\pm}j_0(\kappa^\pm_0R)}{D^{(\pm)}}\, . & r>R
  \end{cases}
  \label{psi2X}
\end{equation}
From the asymptotic behavior of $\psi_1^+(r)$ at $r>R$ we extract the scattering amplitude of the process $D^0\bar D^{*0}\rightarrow D^0\bar D^{*0}$ mediated by a molecular $X$
\begin{equation}
  f_{11}(E) = -\frac{m}{2\pi}\,\frac{\lambda_0j_0^2(\kappa_0^{+}R)}{1-\lambda_0\big(\mathcal{G}_1^{+}+\mathcal{G}_2^{+}\big)}\, .
  \label{f11shell}
\end{equation}
 
\subsection{Fixing the parameters}
 
\begin{figure}[htbp]
    \centering
    \figorplaceholder{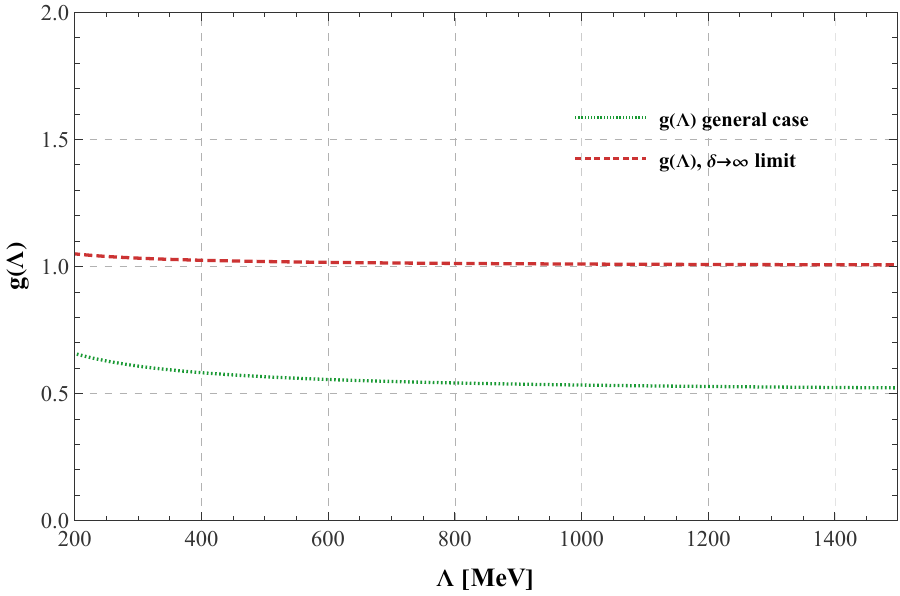}
    \caption{Coupling $g$ as a function of $\Lambda$, obtained from Eq.~\eqref{systemX} for $B=0.05$~MeV, in the coupled-channel case and in the single-channel ($\delta\to\infty$) limit.}
    \label{gLambda}
\end{figure}

\begin{figure}[htbp]
    \centering
    \figorplaceholder{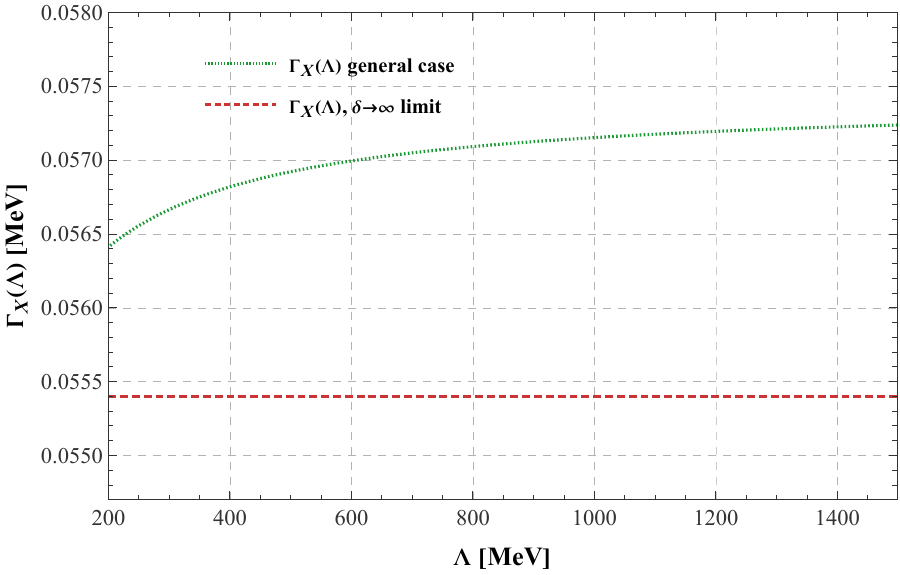}
    \caption{Width $\Gamma_X$ as a function of $\Lambda$, obtained from Eq.~\eqref{systemX} for $B=0.05$~MeV, in the coupled-channel case and in the single-channel ($\delta\to\infty$) limit.}
    \label{gammaXLambda}
\end{figure}

The lineshape~\eqref{f11shell} contains two free parameters: $\lambda_0$ and $\Lambda$.
We define $\lambda_0=-\tfrac{2\pi}{m}\tfrac{g}{\Lambda}$, with $g$ dimensionless, and we fix the binding energy of the $X(3872)$ to be $B=0.05$ MeV.
By imposing that Eq.~\eqref{f11shell} has a pole on the physical sheet at $E=-B-\frac{i}{2}\Gamma_X$, we are left with the system
\begin{equation}
  \begin{cases}
    \Re\!\left(D^{(+)}\!\left(-B-\frac{i}{2}\Gamma_X\right)\right)=0 \\
    \Im\!\left(D^{(+)}\!\left(-B-\frac{i}{2}\Gamma_X\right)\right)=0\, .
  \end{cases}
  \label{systemX}
\end{equation}
Its solutions are the functions $g=g(\Lambda)$ and $\Gamma_X=\Gamma_X(\Lambda)$, shown in Figs.~\ref{gLambda} and~\ref{gammaXLambda}. We see that the predicted decay width of a molecular $X$ is close to that of its constituent $D^{*0}$, with a small correction from the second threshold.
 
 
\subsection{DWBA contribution}
 
The long-range oscillatory potential of pion and photon exchange is treated perturbatively in the distorted-wave Born approximation, since $\alpha,\ \tilde\alpha_1,\ \tilde\alpha_2\ll1$.
Writing the full potential as $V=V_\delta+V_\pi+V_\gamma$, where $V_\delta$ is the delta-shell potential and $V_\pi$ and $V_\gamma$ are the long-range tails of Eq.~\eqref{eq:Vexch}, the full $T$-matrix satisfies
\begin{equation}
  T^\pm=(V_\delta+V_\pi+V_\gamma)+(V_\delta+V_\pi+V_\gamma)\,G_0^{\pm}\,T^{\pm}\, .
\end{equation}
We decompose $T^\pm=T_\delta^\pm+T_\pi^{\pm(1)}+T_\gamma^{\pm(1)}$, where $T_\pi^{\pm(1)}$ and $T_\gamma^{\pm(1)}$ include one insertion of long-range pion and photon exchange, respectively, and solve the equation perturbatively, obtaining
\begin{equation}
  \begin{cases}
    T_{\delta}^\pm=V_{\delta}+V_{\delta}G_0^\pm T_{\delta}^\pm
    \\
    T_\pi^{\pm(1)}=V_\pi+V_\delta G_0^\pm T_\pi^{\pm(1)}+V_\pi G_0^\pm T_\delta^\pm
    \\
    T_\gamma^{\pm(1)}=V_\gamma+V_\delta G_0^\pm T_\gamma^{\pm(1)}+V_\gamma G_0^\pm T_\delta^\pm\, .
  \end{cases}
  \label{eq:system}
\end{equation}
Solving the first equation we find the unperturbed $T$-matrix
\begin{equation}
  T_\delta^\pm=(1-V_\delta G_0^\pm)^{-1} V_\delta\, ,
\end{equation}
from which we obtain the relation
\begin{equation}
  1+T_\delta^\pm G_0^\pm=(1-V_\delta G_0^\pm)^{-1}\, .
  \label{eq:ueue}
\end{equation}
Combining the second and third equations of~\eqref{eq:system} with Eq.~\eqref{eq:ueue} we get
\begin{equation}
  \begin{cases}
    T_\pi^{\pm(1)}=(1+T_\delta^\pm G_0^\pm)\,V_\pi\,(1+G_0^\pm T_\delta^\pm)\\
    T_\gamma^{\pm(1)}=(1+T_\delta^\pm G_0^\pm)\,V_\gamma\,(1+G_0^\pm T_\delta^\pm)\, .
  \end{cases}
\end{equation}
For a generic scattering $i\rightarrow f$ we define the amplitude
\begin{equation}
  f(E,\theta)=-\frac{m}{2\pi}\langle\phi_f|T^+|\phi_i\rangle\, ,
\end{equation}
such that $\frac{d\sigma}{d\Omega}=|f(E,\theta)|^2$.
Introducing the distorted states $|\psi_\delta^\pm\rangle=(1+G_0^\pm T_\delta^\pm)|\phi\rangle$, i.e.\ the exact scattering states of $V_\delta$ alone given in Eqs.~\eqref{psi1X} and~\eqref{psi2X}, the pion and photon contributions to the $T$-matrix can be computed as
\begin{equation}
  \langle\phi_f|T_\pi^{(1)}+T_\gamma^{(1)}|\phi_i\rangle
   =\langle\psi_\delta^-|V_\pi+V_\gamma|\psi_\delta^+\rangle\, .
\end{equation}
This resums all terms of the form $V_\delta^n V_{\pi, \gamma} V_\delta^m$, i.e.\ a single pion or photon exchange with arbitrary short-range rescattering on both sides, while contributions carrying two or more particle exchanges are neglected.
Explicitly, using $\psi^+=\psi^{-*}$, the pion term reads
\begin{equation}
  \langle\psi_\delta^-|V_\pi|\psi_\delta^+\rangle=-\alpha\int d^3r\,\Big[(\psi_1^+)^2+(\psi_2^+)^2-4\,\psi_1^+\psi_2^+\Big]\frac{e^{i\mu r}}{r}\, .
  \label{eq:DWBApi}
\end{equation}
Analogously, the photon term reads
\begin{equation}
  \langle\psi_\delta^-|V_\gamma|\psi_\delta^+\rangle=-\int d^3r\,\Big[\tilde\alpha_1(\psi_1^+)^2+\tilde\alpha_2(\psi_2^+)^2\Big]\frac{e^{i\tilde\mu r}}{r}\, .
  \label{eq:DWBAgamma}
\end{equation}
 
The process of interest has $|\phi_i\rangle=|\phi_f\rangle=|\phi_E^+\rangle=(|D^0\bar D^{*0}\rangle+|\bar D^0 D^{*0}\rangle)/\sqrt{2}$ in S wave, so the inverse of the full amplitude is
\begin{align}
    f^{-1}&=\Big(-\frac{m}{2\pi}\langle\phi_f|T_\delta|\phi_i\rangle-\frac{m}{2\pi}\langle\psi_\delta^-|V_\pi+V_\gamma|\psi_\delta^+\rangle\Big)^{-1} \notag\\
    &=\Big(f_{11}-\frac{m}{2\pi}\langle\psi_\delta^-|V_\pi+V_\gamma|\psi_\delta^+\rangle\Big)^{-1}\, .
    \label{eq:finv}
\end{align}
This scattering amplitude still depends on the free parameter $\Lambda$.
The on-shell condition of the scattering state sets $E+\frac{i}{2}\Gamma_0\equiv \frac{k^2}{2m}$, with $k$ the real modulus of the external momenta, and the effective range expansion~\eqref{eq:ERE} of Eq.~\eqref{eq:finv} at $O(k^2)$ gives the function $r_0=r_0(\Lambda)$.
 
\section{Results and discussion}
\label{sec:results}
 
\begin{figure}[htbp]
    \centering
    \figorplaceholder{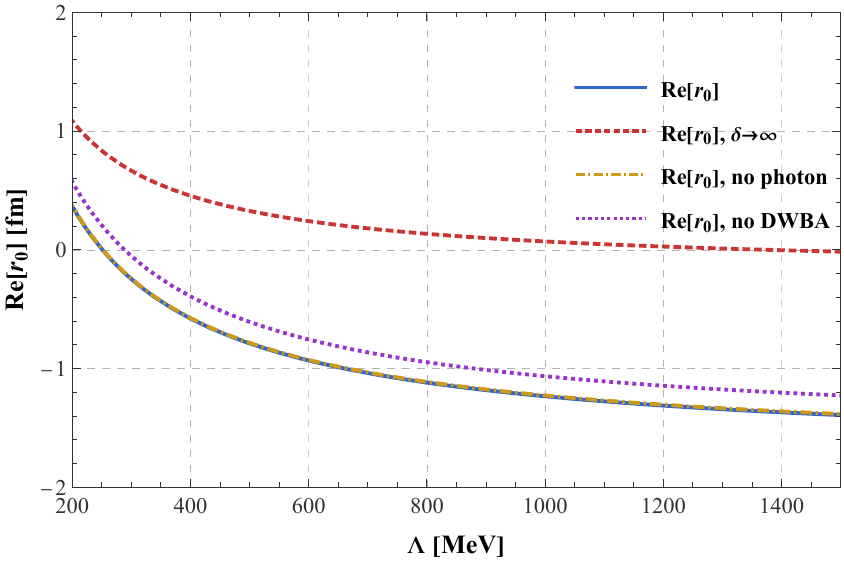}
    \caption{Dependence of $\Re(r_0)$ on $\Lambda$ for $B=0.05$~MeV in the single-channel case ($\delta\rightarrow\infty$), in the coupled-channel model, in the coupled-channel model neglecting the photon, and in the coupled-channel model neglecting DWBA corrections.}
    \label{fig:Rer0}
\end{figure}
\begin{figure}[htbp]
    \centering
    \figorplaceholder{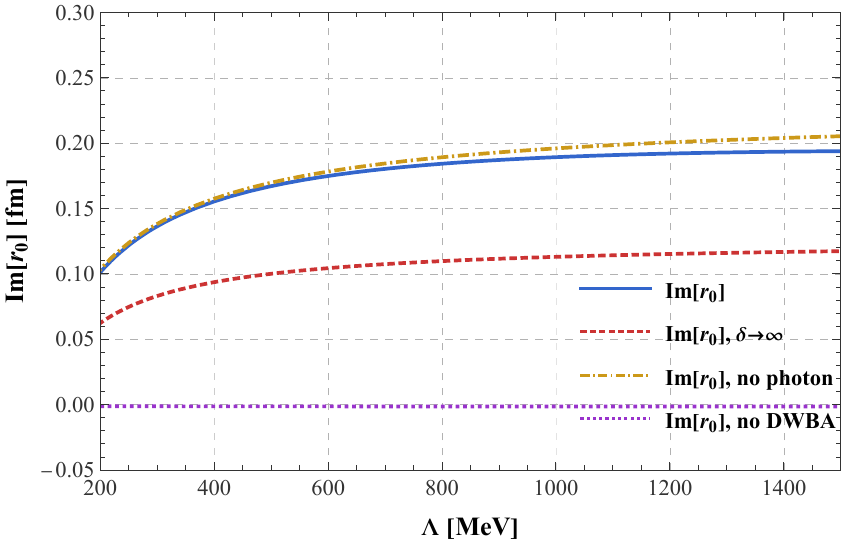}
    \caption{Dependence of $\Im(r_0)$ on $\Lambda$ for $B=0.05$~MeV in the single-channel case ($\delta\rightarrow\infty$), in the coupled-channel model, in the coupled-channel model neglecting the photon, and in the coupled-channel model neglecting DWBA corrections.}
    \label{fig:Imr0}
\end{figure}
 
\subsection{Behavior of $r_0(\Lambda)$ and consistency checks}
 
In Figs.~\ref{fig:Rer0} and~\ref{fig:Imr0} we show $\Re(r_0)$ and $\Im(r_0)$ as functions of $\Lambda$ for $B=0.05\ \text{MeV}$.
The photon contribution is entirely negligible.
 
A first check is that, in the limit $\delta\rightarrow\infty$ and $\Lambda\rightarrow\infty$, we obtain $r_0=(-0.18+0.13\, i)$ fm, precisely the value of Ref.~\cite{Esposito:2023mxw}.
A second check is that, decoupling pions and photons and removing the next-to-leading-order contributions ($\Lambda\rightarrow\infty$), we recover $\Re(r_0)=-\frac{1}{\sqrt{2m\delta}}\approx-1.57$ fm, i.e.\ the contribution of the charged threshold to the effective range~\cite{Baru:2021ldu}, as in the bound of Eq.~\eqref{r0KF}, consistently with Eq.~\eqref{eq:r0estimate}.
The differences in $r_0$ with respect to these limits are due to the next-to-leading-order contributions, encoded in the finite value of $\Lambda\simeq700-800\ \text{MeV}$, of the order of the mass of the first integrated out degree of freedom.
 
\subsection{Physical interpretation of $\Lambda$ and molecular prediction}
 
The cleanest physical interpretation of $\Lambda$ is as the inverse of the typical interaction distance between the constituents of the molecule, since it first appears as the radius of the delta-shell.
This interpretation is verified for the deuteron in Ref.~\cite{Carducci:2026fbz}, where the same delta-shell model, once the experimental scattering length $a_0^{\text{exp}}=5.42\ \text{fm}$~\cite{deSwart:1995ui} is imposed, gives $\Lambda\approx 130\ \text{MeV}$, very close to the pion mass $m_\pi\approx140\ \text{MeV}$ (see also Ref.~\cite{Baru:2021ldu} for the role of range corrections in the effective range expansion of near-threshold states).
One could expect the pion to be the relevant exchanged particle for the $X$ as well.
However, here the pion can go on shell, which yields an oscillatory, non-binding potential~\cite{Esposito:2023mxw,Carducci:2026fbz}.
For the deuteron, the delta-shell model accounts for the Yukawa interaction mediated by the pion.
For the $X$ no such Yukawa potential exists, and pion exchange, with its complex potential, is included explicitly.
The regulator $\Lambda$ has than to be taken close to $m_\rho$, the mass of the first integrated out degree of freedom of our model, so $700\ \text{MeV}\lesssim\Lambda\lesssim 800\ \text{MeV}$. By varying the binding energy in the range $B\in [25, 150]\ \text{keV}$ we obtain the estimates
\begin{equation}
\begin{aligned}
  -1.2\ \text{fm}&\lesssim\Re(r_0)\lesssim-1.1\ \text{fm}\, ,\\
  0.14\ \text{fm}&\lesssim\Im(r_0)\lesssim0.28\ \text{fm}\, .
\end{aligned}
  \label{eq:window}
\end{equation}
 
\subsection{Interpretation of the result}

The size of the result can be understood with the single-threshold analysis of Sec.~\ref{sec:intro}.
For the deuteron, Weinberg's formulas~\cite{Weinberg:1962hj,Weinberg:1965zz} in the purely molecular scenario and Smorodinsky's theorem~\cite{Smorodinsky:1948} give $r_0=O(m_\pi^{-1})\simeq 1.5\ \text{fm}$, consistent with the data~\cite{deSwart:1995ui}.
There the binding is due to the pion, $\Lambda\simeq m_\pi$, and there is no hierarchy between $\Lambda$ and the binding momentum, $\sqrt{2mB}\simeq\Lambda/3$.
For the $X$ we have $\sqrt{2mB}/\Lambda\sim10^{-2}$: the Weinberg corrections $O(\Lambda^{-1})$~\cite{Weinberg:1965zz} are much smaller and the $D^+D^{*-}$ threshold gives a leading-order negative shift, leading to
\begin{equation}
  r_0=-\frac{1}{\sqrt{2m\delta}}+O(m_\rho^{-1})\simeq(-1.6+0.3)\ \text{fm}\simeq-1.2\ \text{fm}\, ,
\end{equation}
consistent with what we found. The widths of the $D^*$ mesons and the exchange of pions and photons do not change this result much.
If the masses of the $D$ mesons and of the pion were such that the decay $D^*\to D\pi$ could not happen on shell, the pion would give a real Yukawa contribution to the binding mechanism of the $X$, with $\Lambda\simeq m_\pi$, leading to
\begin{equation}
  r_0=-\frac{1}{\sqrt{2m\delta}}+O(m_\pi^{-1})\simeq(-1.6+1.5)\ \text{fm}\simeq 0\ \text{fm}\, .
\end{equation}
This is, for example, the case of the $Z_b(10610)$~\cite{Belle:2011aa} in a molecular model~\cite{Bondar:2011ev}: it would be a $B\bar B^{*}$ state, and the decay $B^*\to B\pi$ is not kinematically allowed~\cite{ParticleDataGroup:2024cfk}.
We see that the near-coincidence between the $D^*$--$D$ mass difference and the pion mass not only leads to $\Im(r_0)\neq 0$: by removing the pion from the binding mechanism, it also pushes $\Lambda$ up to $m_\rho$ and creates the hierarchy $\sqrt{2mB}\ll\Lambda$, which makes the effective range of the $X$ so different from the naive expectation based on the deuteron, Eq.~\eqref{r0naive}.
The imaginary part $\Im(r_0)$ is not qualitatively different from that of Ref.~\cite{Esposito:2023mxw}: the presence of the second threshold and the fact that $\Lambda<\infty$ do not change it much.

\section{Conclusions}
\label{sec:conclusions}

For the deuteron, the molecular lineshape $f_+$, with a coupling close to the Landau value, reproduces the measured $r_0>0$~\cite{Carducci:2026fbz}; extrapolated to the $X$, it would predict a large and positive $r_0$, Eq.~\eqref{r0naive}.
We have shown that this extrapolation fails because of the large separation of scales between the binding momentum of the $X$, $\sqrt{2mB}\approx10$~MeV, and $\Lambda\sim m_\rho$.
In this regime the residue at the $X$ pole is very close to the Landau coupling, as appropriate for a shallow molecule, but the coupling $y$ of the auxiliary field is much larger, scaling as $\sqrt{\Lambda}$.
A molecular $X$ has then a negative effective range, slightly above the contribution $-1/\sqrt{2m\delta}$ of the charged threshold, and the two interpretations are distinguished by the value of $r_0$ rather than by its sign.

Considering all the relevant contributions we predict $\Re(r_0)\simeq-1.2\ \text{fm}$, above the lower bound $-1/\sqrt{2m\delta}\simeq-1.6\ \text{fm}$.
If the $X$ is compact, the Flatt\'e $(f_-)$ fit of LHCb~\cite{LHCb:2020xds} extracts its effective range, $\Re(r_0)\simeq-5.34\ \text{fm}$~\cite{Esposito:2021vhu}:
the two hypotheses are thus separated by about four fermi. 
The imaginary part of $r_0$ could serve as a further discriminator, but this requires an additional fit parameter in both the compact and the molecular lineshapes.

Our proposal is the following.
Equations~\eqref{f11shell} and~\eqref{eq:KF} encode the same physics: both are good parametrizations of a molecular $X$.
Equation~\eqref{f11shell} also allow the prediction of the complex $r_0$.
So far the data have been checked against $f_-$ only~\cite{LHCb:2020xds,BESIII:2023hml}: a compact $X$ is compatible with data.
We propose to check also the other possibility: fit the $X$ lineshape with Eq.~\eqref{eq:KF}.
If the fit is good and the extracted $r_0$ falls inside the window of Eq.~\eqref{eq:window}, it would be a strong indication of a molecular $X$.
If the fit is bad, or good but with an $r_0$ outside the window, the compact $X$ is left standing.
Either way, the nature of the $X$ would no longer rest on a choice of Lagrangian, but on the outcome of a fit.

The  discussion reported in this paper, also aimed at refining  some of the statements made in~\cite{Carducci:2026fbz}, should help the ongoing effort to combine data from BESIII and LHCb to test whether a discrimination is possible with the available statistics.  

\appendix
\section{Couplings}
\label{app:couplings}
 
\subsection{The $DD^*\pi$ coupling}
 
The interaction between the $D$ mesons and the pseudo-Goldstone bosons is described by~\cite{Wise:1992hn,Burdman:1992gh,Yan:1992gz,Casalbuoni:1996pg}
\begin{equation}
  \mathcal{L}_\pi=-\frac{2g_\pi}{f_\pi}\,P^{*}_\mu\,\partial^\mu\mathcal{M}\,P^{\dagger}
    +\text{h.c.},
\end{equation}
where $P=(D^0,D^+)$ and $P^{*\mu}$ are the pseudoscalar and vector heavy-meson multiplets and $\mathcal{M}$ is the light pseudoscalar matrix.
The vertices with antimesons are obtained through charge conjugation; in the convention of Ref.~\cite{Esposito:2025hlp} adopted in this work, those containing a single charged antimeson $D^{(*)-}$ acquire an extra minus sign (see Sec.~\ref{sec:molecular}).
The term involving the neutral $D$ mesons is
\begin{equation}
  \mathcal{L}_\pi=-\frac{2g_\pi}{f_\pi}D^{*}_\mu\partial^\mu\frac{\pi^0}{\sqrt2}D^{\dagger}
    +\text{h.c.}=-\hat g_\pi D^{*}_\mu\partial^\mu\pi^0 D^{\dagger}+\text{h.c.},
\end{equation}
with $\hat g_\pi=\sqrt2\,g_\pi/f_\pi$.
Extracting $g_\pi$ from the measured $D^*\to D\pi$ width~\cite{ParticleDataGroup:2024cfk} through
\begin{equation}
  \Gamma_{D^*\to D\pi}=\frac{g_\pi^2|\bm p_\pi|^3}{12\pi f_\pi^2}
\end{equation}
gives $\hat g_\pi=6.0\times10^{-3}\,\text{MeV}^{-1}$, i.e.\ $g_\pi=0.59$, consistent with previous determinations~\cite{Stewart:1998ke,Rosner:2013sha}.
 
\subsection{The $DD^*\gamma$ coupling}
 
The radiative vertex $D^*_a\to D_a\gamma$ is described by~\cite{Amundson:1992yp,Casalbuoni:1996pg}
\begin{equation}
  \mathcal{L}_\gamma=-\frac{e\mu_a}{m_{D^*}}\epsilon^{\mu\nu\alpha\beta}
    \partial_\alpha D^{*}_{a,\nu}\,\partial_\beta A_\mu D,
\end{equation}
with $e\mu_a/2$ the corresponding transition magnetic moment.
The neutral transition rate is
\begin{equation}
  \Gamma_{D^{*0}\to D^0\gamma}=\frac{\alpha_{\rm em}}{3}\frac{m_{D^*}}{m_D}|\mu_0|^2|\bm p_\gamma|^3,
\end{equation}
from which, using the branching fractions of Ref.~\cite{ParticleDataGroup:2024cfk}, we obtain $\mu_0=1.7\times10^{-3}\,\text{MeV}^{-1}$.
Similarly, from the $D^{*+}\to D^+\gamma$ rate we find $\mu_\pm=4.8\times10^{-4}\ \text{MeV}^{-1}$.
 
\bibliography{biblio}
 
\end{document}